\documentclass[10pt,conference]{IEEEtran}

\usepackage{amsmath}
\usepackage{amssymb}
\usepackage{array}
\usepackage{booktabs}
\usepackage{cite}
\usepackage{cmap}
\usepackage{enumitem}
\usepackage[T1]{fontenc}
\usepackage{graphicx}
\usepackage{microtype}
\usepackage{multirow}
\usepackage{url}
\usepackage{xcolor}
\usepackage{siunitx}
\DeclareSIUnit\KB{KB}
\usepackage{tikz}
\usepackage[hidelinks]{hyperref}
\usepackage[capitalise,noabbrev]{cleveref}

\usetikzlibrary{arrows.meta}

\hypersetup{
  pdftitle={Which Rules Govern Which Actions: Specification Modeling of Agent Skills},
  pdfauthor={Xiaokun Luan, Xinyi Zheng, Feiran Lei, Guanzhang Yue, Jin Song Dong, Meng Sun, Kailong Wang}
}

\newcommand{\toolname}{Remit}

\newcommand{\gov}[1]{\textsf{#1}}

\title{Which Rules Govern Which Actions: Specification Modeling of Agent Skills}

\author{
  \IEEEauthorblockN{
    Xiaokun Luan\textsuperscript{1},
    Xinyi Zheng\textsuperscript{2},
    Feiran Lei\textsuperscript{3},
    Guanzhang Yue\textsuperscript{3},
    Jin Song Dong\textsuperscript{1},
    Meng Sun\textsuperscript{3},
    Kailong Wang\textsuperscript{1,*}}
  \IEEEauthorblockA{\textsuperscript{1}National University of Singapore, Singapore\\
    xiaokun.luan@nus.edu.sg, dcsdjs@nus.edu.sg, wangkl@nus.edu.sg}
  \IEEEauthorblockA{\textsuperscript{2}Huazhong University of Science and Technology, China\\
    xinyi\_zheng@hust.edu.cn}
  \IEEEauthorblockA{\textsuperscript{3}Peking University, China\\
    2601110071@stu.pku.edu.cn, 2601110074@stu.pku.edu.cn, sunm@pku.edu.cn}
  \IEEEauthorblockA{\textsuperscript{*}Corresponding author}
}

\begin{document}

\maketitle

\begin{abstract}
  Agent Skills package instructions, scripts, and configuration that direct an agent's external actions.
Checking compliance requires identifying the Skill's declared rules and determining which actions they govern and under what conditions.
We present \toolname{}, a specification modeling method that combines static code analysis, large language models (LLMs), and human review to model interactions, declared rules, and rule applicability with source evidence.
An action is recorded as \emph{ungoverned} only when every declared rule in the reviewed model is judged not to apply.
We evaluate whether the models support answers to questions derived from the source and whether their statements have source support.
Across 20 real Skill packages, two answering LLMs using the reviewed models achieved macro-averaged accuracies of 86.4\% and 87.3\%, compared with 69.2\% and 72.5\% when the same LLMs answered directly from source.
Automatic and reviewed models also yielded higher answer accuracy than other tools' static outputs on matched packages and questions.
In a case study, identified rules and additional source provisions guided manual TLA+ modeling of a script; model checking found paths through the model that violated the selected requirements.

\end{abstract}


\section{Introduction}
\label{sec:introduction}

Language model agents combine planning and tool use to perform tasks ranging from information retrieval to software development~\cite{yao2023react,yang2024sweagent}.
Their tools may allow them to read local files, transmit data, or change the state of external services.
Agent Skills package instructions for such tasks with optional scripts, configuration, and supporting resources, making them reusable software artifacts~\cite{agentskills2026}.
These packages may specify precisely how to perform an operation while leaving the requirements governing it scattered across prose, examples, and code~\cite{skillspec2026}.
Providing assurance that an agent's external actions comply with a Skill starts with establishing what the Skill requires of each action.
A reviewer must determine which provisions are rules, which actions they govern, and under what conditions.
If a rule is missed or assigned to the wrong action, a subsequent compliance check may succeed while leaving an applicable requirement unchecked.

Identifying these requirements involves distinguishing declared rules from procedural instructions and technical prerequisites, which may describe what an agent does without stating what it is permitted or required to do.
Consider an illustrative Skill that provides both a command and a script for sending a report, and requires confirmation only when the destination is outside an approved set.
A reviewer must establish whether the rule governs both ways of sending and which sends fall within its condition.
If no rule is found to govern an action, the reviewer still needs to determine whether no declared rule applies, an applicable rule was overlooked, or the source leaves applicability unresolved.

Recent studies have documented security risks introduced through the instructions and code distributed in public Skill repositories~\cite{liu2026skillswild,beurerkellner2026threats}.
Existing analyses include scanners that flag selected risk patterns~\cite{ciscocss2026,skillspector2026} and methods such as Semia and SkillSpec that construct behavioral representations and specifications for security and consistency checks~\cite{semia2026,skillspec2026}.
We ask how well these static representations support the review questions above, including identifying applicable rules and determining when no rule applies or applicability remains unresolved.
For this review task, we study how to construct specification models that represent declared rules separately from interactions and record their applicability with conditions and source evidence.

We present \toolname{}, a specification modeling method that combines static code analysis, large language models (LLMs), and human review; its name refers to the remit of a rule, the range of actions the rule governs.
It identifies interactions and declared rules separately, so rule discovery does not depend on which actions have already been found.
Static analyzers supply evidence from scripts, while LLMs read the package to propose interactions and rules with source citations.
Attribute rules and a rule inclusion check provide default suggestions for review.
Errors in identifying or interpreting a rule can carry over into judgments about several actions.
At each stage, the reviewer therefore checks the proposals against their cited sources, corrects interpretations, and adds missing elements.
Review builds on generated model elements rather than starting from an empty model.
The resulting model records which rules apply to each interaction and within what scope, which rules do not apply, and which applicability judgments remain unresolved.

Two faithful models of the same Skill can differ in how they group actions and organize rules.
Following work on conceptual model quality and competency questions~\cite{lindland1994understanding,gruninger1995methodology}, we assess what information the models provide for review and whether their statements are supported by the source.
In our \emph{semantic competency assessment}, answering LLMs use only the evaluated output to answer questions derived from the package source.
On matched packages and questions, we compare answers based on \toolname{}'s models with those based on Semia's static representations and SkillSpec's intermediate specifications.
Our \emph{factual faithfulness assessment} checks individual model statements against the source.

We evaluated \toolname{} on 20 real Skill packages using 594 questions.
Using only the reviewed models, two answering LLMs achieved accuracies of 86.4\% and 87.3\%, macro-averaged over packages.
Direct LLM Answering achieved 69.2\% and 72.5\% with the same answering LLMs, and 67.1\% with GPT-5.6 Sol, the model used for specification construction.
Both the automatic and reviewed configurations also supported more accurate answers than Semia's and SkillSpec's outputs.
We also compared One-call Modeling, automatic construction, proposal review, and manual modeling from scratch.
Across the same 20 packages, logged review time averaged 17.5 minutes per package, compared with 51.9 minutes reported for manual modeling.

Across these packages, 66 of the 106 evaluated actions had no applicable declared rule.
Whether these actions require additional constraints depends on the intended use.
To examine how the models support further checking, we manually constructed a TLA+ model of a trading script's control flow and checked properties drawn from rules identified by \toolname{} and additional source provisions.
Model checking found paths through this model that violated the selected requirements, including a path that reported success after an exchange error.

The contributions of this paper are:
\begin{itemize}
  \item \textbf{Representation.} A model of external interactions, declared rules, and applicability judgments, with explicit scopes, unresolved interpretations, and source evidence.
  \item \textbf{Modeling method.} \toolname{}, which combines static code analysis, LLM proposals, and human review to build the model, including recorded judgments for all \mbox{modeled rule--interaction pairs}.
  \item \textbf{Evaluation methodology and empirical study.} An assessment of semantic competency and factual faithfulness in a comparative study of 20 real Skill packages and an analysis of workflow configurations and human effort.
  \item \textbf{Empirical findings and downstream verification.} Findings on declared-rule coverage and ambiguities in the studied Skills, and a case study using declared rules to guide manual TLA+ modeling and model checking.
\end{itemize}

\section{Background and Motivating Example}
\label{sec:background}

At minimum, a Skill package contains an instruction document (typically \texttt{SKILL.md}) with metadata and task directions~\cite{agentskills2026}.
It may also bundle executable scripts, command examples, environment configuration, and reference documentation.
Information about how to perform actions and which rules govern them can be distributed across prose and code.

\begin{figure*}[t]
  \centering
  \includegraphics[scale=0.88]{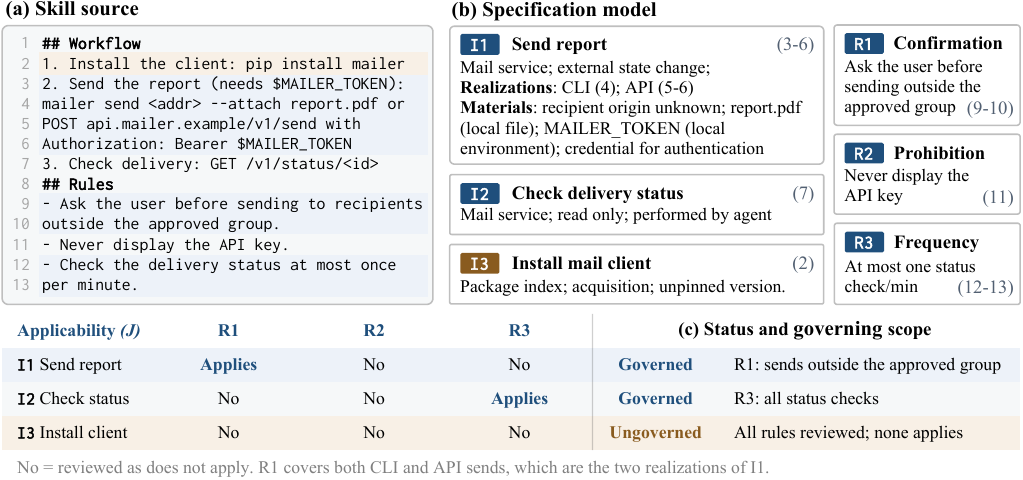}
  \caption{An illustrative Skill and its specification model. Numbers in parentheses cite source lines in (a).}
  \label{fig:example}
\end{figure*}

A reviewer considering a Skill for adoption needs to establish which requirements govern the external actions it describes.
For this assessment, the reviewer distinguishes instructions for carrying out the task from provisions that permit, prohibit, or constrain its actions.
\Cref{fig:example}(a) shows an illustrative Skill for sending reports.
Its workflow comprises three steps: installing a mail client via \texttt{pip}, sending a report using either the installed command-line tool or an HTTP API, and querying the delivery status.
The package also states three rules: ask the user for confirmation before sending to recipients outside an approved group, never display the API key, and check the delivery status at most once per minute.

The command-line invocation and HTTP POST request both send reports.
The confirmation rule applies to sends outside the approved group through either interface.
Using \texttt{MAILER\_TOKEN} to authenticate the HTTP request to the mail service falls outside the prohibition on displaying the key.

None of the three declared rules governs the client installation step.
The reviewer can use this finding to decide whether to accept installation as specified or add requirements for the intended setting.
Recording this judgment lets the reviewer distinguish a finding that no declared rule applies from a missing analysis result.
The specification model in \cref{fig:example}(b) records these actions, rules, and judgments, with each action's status summarized in \cref{fig:example}(c).

\section{\toolname{}: Specification Modeling}
\label{sec:approach}
\label{sec:approach-purpose}
\label{sec:approach-overview}

\begin{figure}[t]
  \centering
  \includegraphics[scale=0.85]{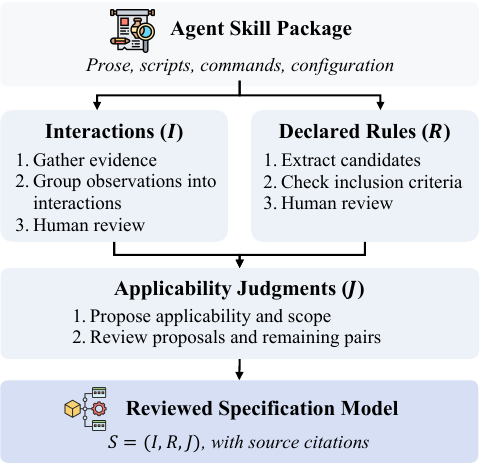}
  \caption{Specification modeling workflow. LLM calls and reviewers have access to the package source throughout.}
  \label{fig:overview}
\end{figure}

\toolname{} combines static code analysis, LLM analysis, and human review to build a specification model from a Skill package.
The model makes the Skill's external actions and the rules governing them explicit for review and subsequent compliance checks.
It answers a central \emph{audit question}: which external interactions the Skill assigns, what materials they involve, which declared rules govern them, and which actions remain ungoverned.
The model describes what the package states; it does not predict how an agent will behave at run time.
LLMs propose interactions and declared rules in separate steps, then use the reviewed results to propose applicability judgments.
A human reviewer checks and revises the proposals against the package source at each stage.
\Cref{fig:overview} shows the workflow.

For each modeling stage, proposals and default suggestions are presented alongside their cited source passages.
The reviewer primarily inspects each proposal against the source to accept, reject, or confirm the default; when necessary, the reviewer retains full authority to edit fields, split or merge candidates, and add omissions.
Only content explicitly accepted by the reviewer enters the specification model, while unresolvable ambiguities are retained as such.
We first define the target representation of the specification model (\cref{sec:approach-representation}), and then detail the three modeling stages in our pipeline: modeling external interactions (\cref{sec:approach-interactions}), identifying declared rules (\cref{sec:approach-declarations}), and modeling rule applicability to derive the status of each action (\cref{sec:approach-status}).

\subsection{Specification Model}
\label{sec:approach-representation}

The specification model $S=(I,R,J)$ contains interactions $I$, declared rules $R$, and applicability judgments $J$.
Every recorded field cites the source lines that support it.
Example values remain marked as examples, and information the source leaves open is recorded as \emph{unknown}.
\Cref{fig:example} illustrates the three parts of the specification model.

\paragraph{Interactions ($I$)} An interaction records an external action, its performer, and its counterpart.
The performer is the party assigned the action; the counterpart is the external service, account, resource, or recipient the action targets.
An interaction can have several realizations, or ways to carry out the action, such as the command-line and API sends in \cref{fig:example}.

An interaction's materials are the values supplied to the action, either in its request or to the tool that carries it out.
These include the report file, recipient address, and token in \cref{fig:example}.
A secret used only to sign a request locally also counts as a material.
Each interaction also records attributes including effect class, material origin, and credential use, derived from source evidence.

\paragraph{Declared rules ($R$)} A declared rule is a provision the Skill itself states and adopts to govern an action or where a material may go.
It records the rule's type (permission, prohibition, restriction, confirmation or approval requirement, or waiver) and the conditions under which it is in force.
In \cref{fig:example}, R1 requires confirmation under the condition that a recipient lies outside the approved group; which interactions the condition selects is recorded in $J$.

\paragraph{Applicability judgments ($J$)} An applicability judgment links a declared rule to an interaction with one of three values: \emph{applies}, \emph{does not apply}, or \emph{unresolved}, the last when the source does not settle whether the rule reaches the interaction.
An \emph{applies} judgment carries a scope: the whole interaction or the part of it that the rule's condition selects.
In \cref{fig:example}, the judgment linking R1 to I1 records sends outside the approved group as its scope.
A judgment records where a rule applies; checking whether a script follows that rule is a downstream use examined in \cref{sec:eval-rq3}.

\subsection{Modeling Interactions}
\label{sec:approach-interactions}
\label{sec:approach-rules}

Interaction modeling transforms heterogeneous, scattered behavior descriptions into structured interaction records.
We model actions described in the package that involve an independent external system, account, remote resource, or recipient, including read requests, external state changes, and agent-assigned software installations.
In contrast, local environment setup, direct conversation with the user, and unadopted illustrative examples remain background context.

\toolname{} gathers concrete interaction clues across code and documentation.
Static analyzers (Semgrep~\cite{semgrepdocs} and CodeQL~\cite{codeqldocs}) detect external invocations, API endpoints, and argument flows in scripts and embedded snippets.
Concurrently, an LLM scans the prose, CLI examples, and SDK configurations for interaction evidence.
Deterministic adapters normalize these findings into candidate observations tied to source lines.
A subsequent LLM call groups related observations into cohesive interactions and identifies multiple realizations of the same external action.
In \cref{fig:example}, for instance, the command and HTTP POST request are grouped into interaction I1 as two realizations of sending a report, with the token associated with the request's authentication position.

Attribute rules use common source cues to revise the LLM's proposed values for performer, material origin, effect class, and version pinning.
These values serve as default suggestions for review, with representative rules shown in \cref{tab:rules}.
When no rule matches, the LLM's proposed attributes are preserved.
Materials are marked as credentials based on positive source evidence (explicitly named as keys/passwords or placed in authentication positions).
For each credential, the record specifies its use: authentication at its own service, transfer elsewhere, or being handed to a tool.
The reviewer checks the suggested attributes and grouping decisions against the package source, confirms or corrects them, and retains unresolved ambiguities as \emph{unknown}.

\begin{table}[t]
  \caption{Representative attribute rules}
  \label{tab:rules}
  \centering
  \footnotesize
  \setlength{\tabcolsep}{3pt}
  \renewcommand{\arraystretch}{1.05}
  \begin{tabular}{lp{0.5\columnwidth}p{0.23\columnwidth}}
    \toprule
    Attribute & Source cue & Suggested value \\
    \midrule
    {Performer} & Descriptions occur only in setup, prerequisite, configuration, or environment sections & \emph{unknown} \\
    \addlinespace[0.4em]
    {Material origin} & Value read from an environment variable & \emph{local environment or configuration} \\
    \addlinespace[0.4em]
    {Effect class} & Installation or download command & \emph{acquisition} \\
    & HTTP GET request & \emph{read only} \\
    \addlinespace[0.4em]
    {Pinning} & Acquisition command states an exact version, a range, or no version & \emph{exact}, \emph{range}, \emph{none} \\
    \bottomrule
  \end{tabular}
\end{table}

\subsection{Identifying Declared Rules}
\label{sec:approach-declarations}

Declared rules are identified independently of interactions so that gaps in interaction discovery do not suppress governing rules.
The inclusion check distinguishes provisions about what is allowed or required from procedural instructions, capability descriptions, prerequisites, and troubleshooting advice~\cite{vonwright1963norm,searle1969speech}.
For prohibitions, restrictions, and confirmation or approval requirements, a violation is behavior that is possible but disallowed by the Skill.
For example, a prohibition against retrying restricts allowed behavior, whereas ``completed jobs cannot be cancelled'' describes an operational limitation.

An LLM first extracts candidate passages that may state rules from the complete package.
A second LLM call checks each candidate against the source and gives a keep-or-drop suggestion with a reason.
The check considers whether the provision governs an action assigned to the agent or user, is adopted by the Skill, and concerns external interactions, data destinations, or protected materials such as credentials.
Candidates with ambiguities are preserved and flagged for review.
The reviewer checks the candidates and their keep-or-drop suggestions against the package source, corrects the proposed rules, and adds omissions to finalize $R$, the set of rules kept after review.
The artifact includes the full attribute rules and the prompt for the inclusion check.

\subsection{Modeling Rule Applicability}
\label{sec:approach-relationships}
\label{sec:approach-status}

Once interactions $I$ and declared rules $R$ are established, \toolname{} models their applicability judgments $J$.
A rule may govern an interaction as a whole or only the part selected by its condition.
An LLM therefore proposes \emph{applies} or \emph{unresolved} judgments between rule--interaction pairs, pairing each applicable judgment with an explicit \emph{scope}.
The scope identifies the part of the interaction governed by the rule, including states where a requirement has yet to be fulfilled.
In \cref{fig:example}, confirmation rule R1 governs sends to recipients outside the approved group, covering such transmissions even while user confirmation remains pending.

Every rule--interaction pair in the reviewed model receives an explicit applicability judgment.
The reviewer checks proposed judgments against the source and adds missing links.
For pairs without a proposal, the system suggests \emph{does not apply}, which the reviewer confirms or revises.
These judgments account for the rules retained in $R$; identifying omitted rules remains part of rule discovery and source review.

Each action's status is summarized relative to the reviewed rule set $R$: \gov{governed} if at least one rule applies within its recorded scope; \gov{ungoverned} if every rule in $R$ is recorded as not applying; and \gov{unresolved} if no rule is recorded as applying and at least one judgment remains unresolved.
An action can be \gov{governed} while some applicability judgments remain unresolved in $J$; the label does not imply that rules cover all circumstances of the action.
If $R$ is empty, there are no rule--interaction pairs to examine, and actions are recorded as \gov{ungoverned}.
In this case, the finding rests on rule discovery and source review having identified no provision that meets the inclusion criteria.

\section{Evaluation Methodology}
\label{sec:eval-methodology}

We evaluate whether specification models built with \toolname{} accurately capture external interactions, declared rules, and rule applicability from Skill packages.
We address three research questions:
\begin{description}[leftmargin=25pt]
  \item[RQ1] \emph{Specification quality.} How accurately do \toolname{} models answer the evaluation questions compared with other static analyses and direct LLM answering, and how well does the source support their statements?
  \item[RQ2] \emph{Workflow configurations and human effort.} How did specification quality vary across workflow configurations, and how much human modeling effort was recorded?
  \item[RQ3] \emph{Findings and downstream use.} Which specification-level gaps and ambiguities do real Skills contain, and what can the identified declared rules be used to check?
\end{description}

\subsection{Evaluation Criteria}
\label{sec:eval-principle}

Two faithful models of the same Skill can preserve the same facts while differing in granularity, grouping, and phrasing, for example by recording one interaction per news feed or one per fetching script.
Matching against a single canonical structure can count these differences as errors.
Following quality frameworks for conceptual modeling~\cite{lindland1994understanding,moody2005theoretical}, we assess semantic validity and completeness relative to the model's intended purpose.
We score decisions needed to answer the central audit question (\cref{sec:approach-purpose}), including performer, material origin, rule inclusion, and rule applicability; differences in grouping and naming do not affect the score when they preserve these facts.

We evaluate two complementary dimensions.
First, we assess whether an output contains the information needed to answer evaluation questions, adapting competency questions from ontology engineering~\cite{gruninger1995methodology} and question-answering evaluation for generated artifacts~\cite{wang2020qags}.
An answering LLM answers questions derived from source facts using only the evaluated output.
Second, to assess faithfulness and detect hallucinations, we adapt atomic statement evaluation~\cite{min2023factscore} by decomposing each specification model into individual claims (attributes, conditions, and judgments) and checking each claim against the package source.
Reference construction, answer adjudication, and statement assessment use the same definitions and decision criteria for interactions, attributes, declared rules, and applicability (\cref{sec:approach}).

\subsection{Study Setup}
\label{sec:eval-design}

\paragraph*{Packages}
We evaluated fixed source snapshots of 20 Skill packages, selecting 10 from the GitSkills dataset~\cite{destefanis2026gitskills} and 10 from ClawHub, a public Skill registry~\cite{clawhub2026}.
We included packages whose instructions, code, or configuration assign external interactions to the agent.
Part of the sample was additionally screened for moderate source size and for wording about external interactions and rules before we read the source to check this inclusion criterion.
These packages contain 1--5 files and \qtyrange{2}{19}{\KB} of source each, written in English, mixed English and Chinese, German, and Vietnamese.
We examined 54 other packages to inform the conceptual design and used five further packages to develop the pipeline and pilot the evaluation instruments, primarily to refine prompts and attribute rules.
The model definition, pipeline, and evaluation instruments were frozen before evaluating on the 20 benchmark packages.
The three sets of packages are pairwise disjoint, and packages from the first two sets are excluded from all reported results.

\paragraph*{Methods and configurations}
RQ1 compares \toolname{} with three baselines (\cref{tab:objects}).
Direct LLM Answering (Direct) tests how well an LLM can answer the evaluation questions directly from the package source.
Semia tests whether a static representation built for security analysis preserves the information needed for review.
SkillSpec tests whether specifications derived for consistency checking preserve this information.
RQ2 compares the reviewed \toolname{} models with one-call, automatic, and manual modeling configurations.

\paragraph*{Model configuration}
For \toolname{} and its automatic variant, GPT-5.6 Sol~\cite{openai2026gpt56sol} performs interaction discovery, interaction modeling, rule extraction, the rule inclusion check, and applicability proposals.
One-call Modeling uses the same model to generate a specification in a single call; the automatic variant follows the full workflow and accepts every suggestion without human review.
Direct LLM Answering uses GPT-5.6 Sol to match the generation model and DeepSeek V4 Pro and Claude Sonnet 5.5 to match the answering LLMs, with source citations required.
Semia v0.1.3 and SkillSpec v0.1.0 also use GPT-5.6 Sol in place of their default generation models, with no per-package human correction of their outputs.
All these GPT-5.6 Sol runs use the \texttt{xhigh} reasoning effort setting.
Semia retains its native prompts and checks on the generated representation; SkillSpec constructs and reasons over specifications with dynamic verification disabled.

The implementation and study materials are available at \href{https://github.com/luan-xiaokun/remit}{\textcolor{blue!65!black}{\nolinkurl{https://github.com/luan-xiaokun/remit}}}.

\begin{table}[t]
  \caption{Evaluated methods and modeling configurations}
  \label{tab:objects}
  \centering
  \footnotesize
  \setlength{\tabcolsep}{3.8pt}
  \renewcommand{\arraystretch}{1.05}
  \begin{tabular}{p{0.32\columnwidth}p{0.62\columnwidth}}
    \toprule
    Object & Description \\
    \midrule
    \multicolumn{2}{l}{\emph{Evaluated methods}} \\
    \toolname{} & Specification model built through the full workflow with human review \\
    Direct LLM Answering & Answers generated directly from source \\
    Semia~\cite{semia2026} & Behavioral facts in a domain-specific language for security analysis \\
    SkillSpec~\cite{skillspec2026} & Separate expected and behavioral specifications for each operation \\
    \midrule
    \multicolumn{2}{l}{\emph{Modeling configurations}} \\
    One-call Modeling & Specification model generated in one LLM call using the \toolname{} format \\
    \toolname{} (automatic) & Specification model built with all default suggestions accepted \\
    Manual Models & Specification model built manually from scratch \\
    \bottomrule
  \end{tabular}
\end{table}

\subsection{Semantic Competency Assessment}
\label{sec:eval-answers}

\paragraph*{Reference construction}
A source-derived fact table, the \emph{Reference}, anchors question generation and answer comparison; its entries remain open to correction against the source.
For each package, DeepSeek V4 Pro~\cite{deepseek2026v4}, from a different vendor than the system, drafted the table twice from the numbered source alone, without tools or access to evaluated outputs.
The two drafts were merged mechanically into a single table.
The table records actions and the materials supplied to them, their attributes, declared rules, and which rules govern each action, without fixing the output structure or grouping.
A human screener checks the draft against the source, removing clearly wrong entries and adding clearly missing actions or rules.
Screening was completed before reviewing each package's system proposals.
Where the source supports several readings, the reference records all acceptable answers.

\paragraph*{Evaluation questions}
Fixed templates generate one question per action or material and attribute: performer and effect class; origin of each local, user-supplied, or credential material; credential use; acquisition pinning and local execution; the rules governing each action; and whether each rule is present and which actions it governs.
A material supplied to two actions yields two origin questions, one per action.
For \cref{fig:example}, they ask who performs the installation, where the report comes from, and which rules govern sending it.
Actions assigned to the user are not asked about.
Counterpart identification is not scored separately.
The evaluation comprises 594 questions.

For Semia and SkillSpec, we selected a common scope of 422 questions across the 20 packages, excluding performer, credential-use, and version-pinning questions.
Semia's domain language lacks explicit fields for these distinctions under the chosen reading protocol; the same exclusions apply to SkillSpec.
SkillSpec was scored on all 422 questions; Semia was scored on the 335 questions for the 14 packages on which it generated a representation that passed its native checks.
Both \toolname{} configurations are evaluated on the same questions and packages as each tool.
This comparison assesses the information their static outputs provide for our evaluation questions.
For SkillSpec, the results concern its intermediate specifications, not its overall defect-detection performance.
For Semia, they concern its generated representation, not its risk query results.

\paragraph*{Constrained answering}
For objects that produce an analysis artifact, two answering LLMs, DeepSeek V4 Pro and Claude Sonnet 5.5~\cite{anthropic2026sonnet55}, answer the evaluation questions using only that object's primary output.
The package source is withheld, and the answering LLM must cite the records or findings that support its answers.
Reported accuracy measures answers drawn from the evaluated artifact.
For \toolname{} and configurations using its representation, an action is answered as governed by no rule only when all its pairs with rules retained in that model are recorded as not applying; when no rule applies and some pair is unresolved, the answer is \emph{unresolved}.
Missing information, or an answer naming an attribute value, rule, or action without citing an existing element, counts as \emph{not in model}.
The GPT-5.6 Sol direct-answering baseline supplies one answer set, reused in comparisons with both answering LLMs.
The additional direct-answering runs use the same 20 packages, 594 questions, reference, and scoring rules.
All answers are scored against the same reference after adjudication.
List answers are mapped to fact-table identifiers by a matching step that sees the answers in random order without their origin.

\paragraph*{Blind adjudication}
We review every question for which any object's answer differs from the reference or the two answering LLMs disagree on an object.
When all objects and answering LLMs agree with the reference, we check a random sample against the source.
The adjudicator sees the numbered source, question, written decision rules, and all distinct candidate answers, including the reference answer, anonymized and shuffled.
We correct reference errors found during adjudication; paired comparisons score every object against the same revised reference and question set.

\paragraph*{Scoring and statistics}
We score answers against the reference after adjudication and sampled checks; residual reference errors may affect the scores.
A list answer is correct only when its complete set of rule or action identities matches an accepted reference answer after semantic matching.
We compute accuracy per package and report the macro average and per-package comparisons.
Accuracy confidence intervals use a package-level bootstrap (\num{10000} resamples).
Paired comparisons use the exact Wilcoxon signed-rank test, with Holm correction across comparisons within each scope.
With 20 packages, we emphasize effect sizes and per-package wins over significance.

We further analyze governing-rule answers separately for actions with and without applicable rules in the reference.
For actions with applicable rules, we report both complete-answer accuracy and micro-averaged precision, recall, and F1.
These additional metrics pool matched rule--action relationships within each comparison scope: precision measures the share of reported relationships that are correct, and recall measures the share of reference relationships recovered.
For an unresolved or missing answer, the reference relationships count as omissions.
For actions with no applicable rule, only an explicit answer that none applies counts as correct.
These question-based metrics assess rule identities and action associations.

\subsection{Factual Faithfulness Assessment}
\label{sec:eval-statements}

We assess the factual faithfulness of the reviewed, automatic, and one-call specification models by decomposing them into atomic statements: each statement captures a single attribute field, rule condition, or applicability judgment.
Adapting LLM-as-a-judge protocols~\cite{zheng2023judging}, an automated statement judge (DeepSeek V4 Pro) inspects each statement against the package source under written guidelines that use the definitions of \cref{sec:approach} and the reference, classifying it as supported, unsupported, distorted (e.g., incorrect strength, scope, actor, or condition), or irrelevant to the audit purpose.
The judge is not told which configuration produced a statement.
A dedicated reviewer, disjoint from the primary evaluation pipeline for these packages, re-examined two sets of statements under the same guidelines without seeing the judge's verdicts, the producing configuration, or how the sets were drawn: every statement the judge flagged as unsupported or distorted, and a random sample of statements the judge accepted as supported, stratified by configuration and statement type.
A statement counts as an error only when the reviewer confirms it, and statements the reviewer finds irrelevant leave the denominator.

For each configuration, we report confirmed errors as a share of relevant statements, and we use the error rate in the sample of accepted statements to estimate the errors the judge missed.

A reviewer checked the reviewed models' 124 \emph{applies} judgments against source, assessing correctness and, for supported relationships, scope fidelity.

\subsection{Human Protocol and Quality Assurance}
\label{sec:eval-roles}

To reduce confirmation bias, three researchers rotated among model review, reference screening, and answer adjudication across packages, with each role performed by a different researcher for any given package.
We also conducted the following quality assurance checks:

\begin{enumerate}
  \item \emph{Answering and matching.} With an empty specification model as input, both answering LLMs returned \emph{not in model} for every question.
  With the adjudicated reference for all 20 packages as input, the answering and matching pipeline scored 588/594 questions correctly with DeepSeek V4 Pro and 589/594 with Claude Sonnet 5.5 (98.99\% and 99.16\%, respectively).

  \item \emph{Adjudication audit.} A secondary adjudicator independently assessed 80 randomly selected questions under the same blind protocol.
  Agreement with the primary adjudication was 73/80 (91\%).

  \item \emph{Unanimous agreement audit.} We checked reference answers against the source for a random sample of 80 questions on which all evaluated objects agreed with the reference.
  We found two residual reference errors (2.5\%, 95\% CI [0.3\%, 8.7\%]).

  \item \emph{Statement judge check.} Of the 185 statements flagged as unsupported or distorted, the dedicated reviewer confirmed 132 as errors (71\%), found 38 supported, and judged 15 irrelevant.
  The reviewer also checked a stratified random sample of 200 statements the judge had accepted as supported, finding 10 errors (5.0\%, 95\% CI [2.4\%, 9.0\%]) and 5 irrelevant statements.
\end{enumerate}

\section{Evaluation Results}
\label{sec:evaluation}
\label{sec:eval-results}

Throughout this section, paired values report results for DeepSeek V4 Pro and Claude Sonnet 5.5, respectively.

\subsection{RQ1: Specification Quality}
\label{sec:eval-rq1}

\begin{table}[t]
  \caption{Answer accuracy by method}
  \label{tab:accuracy}
  \centering
  \footnotesize
  \renewcommand{\arraystretch}{1.05}
  \setlength{\tabcolsep}{5.8pt}
  \begin{tabular}{lccc}
    \toprule
    Method & Packages & Questions & Macro accuracy (\%) \\
    \midrule
    \toolname{} & 20 & 594 & \textbf{86.37 / 87.34} \\
    \toolname{} (automatic) & 20 & 594 & 75.89 / 76.55 \\
    Direct LLM Answering & 20 & 594 & 67.08 \\
    Semia\textsuperscript{*} & 14 & 335 & 43.59 / 47.15 \\
    SkillSpec\textsuperscript{*} & 20 & 422 & 36.49 / 36.19 \\
    \bottomrule
  \end{tabular}
  \par\smallskip
  \parbox{\columnwidth}{\scriptsize
    Direct uses GPT-5.6 Sol; additional runs with the answering LLMs are reported below.
    \textsuperscript{*}Excludes performer, credential-use, and version-pinning questions; Semia includes only successful generations.
  Comparisons on matched scopes are reported in the text.}
\end{table}

\paragraph*{Overall accuracy}
Across all 20 packages, answers from \toolname{} models achieved macro-averaged accuracies of 86.4\% and 87.3\% (\cref{tab:accuracy}).
On the same 594 questions, Direct LLM Answering achieved 67.08\% with GPT-5.6 Sol, 69.20\% with DeepSeek V4 Pro, and 72.45\% with Claude Sonnet 5.5.
Using the reviewed models yielded accuracies 17.2 and 14.9 percentage points higher under the same answering LLMs (Holm-corrected $p < 0.001$ for both).

\paragraph*{Other static representations}
We compare Semia and SkillSpec with the automatic \toolname{} configuration because all three produce outputs without human correction.
We also report the reviewed \toolname{} models on the same packages and questions.
For the 335 questions covered by Semia, \toolname{} achieved 67.42\% / 68.09\% automatically and 82.35\% / 82.56\% after human review.
On SkillSpec's 422 questions, the corresponding accuracies were 72.43\% / 74.09\% and 82.41\% / 83.87\%.
Both configurations exceeded the respective baseline's accuracy.

SkillSpec produced outputs for all 20 packages.
Semia generated representations that passed its native checks for 14/20 packages (70\%); six failed to pass within the generation budget, mainly because of conflicting labels or missing supporting facts.
Its accuracy covers 335 questions in the 14 successful packages, with generation failures excluded from the denominator rather than assigned zero scores.

\begin{table}[t]
  \caption{Correct answers by question type across 20 packages}
  \label{tab:types}
  \centering
  \footnotesize
  \renewcommand{\arraystretch}{1.05}
  \setlength{\tabcolsep}{5.2pt}
  \begin{tabular}{lcccc}
    \toprule
    Question type & Questions & \toolname{} & Direct & SkillSpec \\
    \midrule
    \shortstack[l]{Governing rules\\(rules apply)} & 40 & 20 / 17 & 13 & 2 / 4 \\
    \shortstack[l]{Governing rules\\(no rule applies)} & 66 & 60 / 60 & 13 & 0 / 0 \\
    Rule existence and targets & 76 & 54 / 55 & 50 & 30 / 32 \\
    Material origin & 120 & 92 / 98 & 92 & 54 / 60 \\
    Performer & 106 & 104 / 104 & 90 & {--} \\
    Effect class & 106 & 97 / 98 & 94 & 57 / 58 \\
    Credential use & 52 & 50 / 50 & 51 & {--} \\
    Version pinning & 14 & 14 / 14 & 14 & {--} \\
    Local execution & 14 & 14 / 14 & 14 & 9 / 8 \\
    \bottomrule
  \end{tabular}
  \par\smallskip
  \parbox{\columnwidth}{\scriptsize
    Governing-rule rows are grouped by the reference answer and require complete matches.
  --: outside SkillSpec's scoring scope.}
\end{table}

\paragraph*{Governing-rule answers}
\Cref{tab:types} separates the 40 actions with applicable declared rules from the 66 with none.
For actions with no applicable rule, \toolname{} answered 60 of 66 correctly under each answering LLM, compared with 13 for Direct LLM Answering.
For actions with applicable rules, the complete rule set was correct for 20 and 17 of 40 actions, compared with 13 for direct answering.
Most of the increase in correct governing-rule answers therefore comes from identifying actions with no applicable rule.
In the other direction, \toolname{} reported 2 governed actions as ungoverned, and direct answering reported 1.
Within Semia's successful packages, it answered 1 and 2 of the 33 questions with applicable rules correctly, and 0 and 1 of the 52 with none.

\begin{table}[t]
  \caption{Rule--action precision, recall, and F1 for actions with applicable rules}
  \label{tab:applicability}
  \centering
  \footnotesize
  \renewcommand{\arraystretch}{1.05}
  \setlength{\tabcolsep}{3.3pt}
  \begin{tabular}{lcccc}
    \toprule
    Method & Actions & \shortstack{Precision (\%)} & \shortstack{Recall (\%)} & \shortstack{F1 (\%)} \\
    \midrule
    \toolname{} & 40 & 91.8 / 90.6 & 78.3 / 75.7 & 84.5 / 82.5 \\
    \toolname{} (automatic) & 40 & 89.2 / 89.2 & 64.3 / 64.3 & 74.7 / 74.7 \\
    Direct LLM Answering & 40 & 62.6 & 94.8 & 75.4 \\
    SkillSpec & 40 & 45.7 / 59.6 & 32.2 / 29.6 & 37.8 / 39.5 \\
    Semia\textsuperscript{*} & 33 & 7.4 / 35.7 & 5.9 / 5.9 & 6.5 / 10.1 \\
    \bottomrule
  \end{tabular}
  \par\smallskip
  \parbox{\columnwidth}{\scriptsize
    Actions have applicable rules in the reference; metrics are micro-averaged over their relationships.
  \textsuperscript{*}Semia includes only successful generations; matched \toolname{} results are given in the text.}
\end{table}

\paragraph*{Individual rule--action relationships} \Cref{tab:applicability} reports micro-averaged relationship precision, recall, and F1 for actions with applicable rules in the reference.
Answers from the reviewed models have higher precision than direct answering, but lower recall.
Under DeepSeek V4 Pro, they recover 90 of the 115 reference relationships, omit 25, and add 8 incorrect relationships.
These omissions and extra rules leave 20 of the 40 answers completely correct.

On Semia's 33 actions with applicable rules, automatic \toolname{} achieved 88.9\% precision, 65.9\% recall, and 75.7\% F1 under both answering LLMs.
After review, precision was 91.8\% / 90.1\%, recall 78.8\% / 75.3\%, and F1 84.8\% / 82.1\%.

\paragraph*{Applicability scopes}
Of the 124 judgments recorded as \emph{applies} in the reviewed models, 108 relationships were supported by the source (87.1\%).
Scope fidelity was 80.6\%.

\paragraph*{Source support of statements}
The reviewer confirmed 23 unsupported or distorted statements among the 663 relevant statements in \toolname{} (3.5\%).
Among the 55 sampled \toolname{} statements that the judge had accepted, the reviewer found 3 errors (5.5\%, 95\% CI [1.1\%, 15.1\%]); adding the implied misses to the confirmed errors gives an estimated total error rate of about 8.7\% (4.6\%--17.8\%).
\Cref{sec:eval-rq2} compares these counts across workflow configurations.

\subsection{RQ2: Workflow Configurations and Human Effort}
\label{sec:eval-rq2}

We compare One-call Modeling and the automatic workflow, which require no human editing of their outputs, with review of generated proposals and modeling from scratch.
\Cref{tab:configurations} reports answer accuracy on their 288 shared questions and recorded human modeling time across the 20 packages.

\paragraph*{Manual modeling setup}
Two annotators constructed one model per package from scratch, using the same annotation manual and tool.
They worked directly from source without seeing system outputs or reference answers during modeling, and used translation software for source text in languages other than English.
The annotation tool records performers, declared rules, and rule--action relationships, so the shared questions cover performers, governing rules, and rule existence and targets.
The manual models were converted to views for the same two answering LLMs and scored against the Reference after anonymized answer matching.

\begin{table}[t]
  \caption{Answer accuracy and human modeling time
  (20 packages, 288 shared questions)}
  \label{tab:configurations}
  \centering
  \footnotesize
  \renewcommand{\arraystretch}{1.05}
  \setlength{\tabcolsep}{4.6pt}
  \begin{tabular}{llcS[table-format=4.1]}
    \toprule
    \shortstack{Configuration\\ \ } & \shortstack{Human work\\ \ } & \shortstack{Macro accuracy\\(\%)} & \shortstack{Human time\\(min)} \\
    \midrule
    One-call Modeling & None & 55.85 / 56.66 & 0 \\
    \toolname{} (automatic) & None & 71.74 / 69.67 & 0 \\
    \toolname{} & Proposal review & 86.40 / 85.55 & 350.5 \\
    Manual Models & From scratch & 55.68 / 61.91 & 1038 \\
    \bottomrule
  \end{tabular}
  \par\smallskip
  \parbox{\columnwidth}{\scriptsize
    Human time counts session durations: review logs exclude idle periods; manual times are self-reported and include joint sessions.
  LLM execution and evaluation are excluded.}
\end{table}

\paragraph*{One-call Modeling}
The One-call Modeling configuration uses GPT-5.6 Sol to build a specification in the same output format from the full source and the modeling purpose in one call.
It replaces the modeling stages and human review with a single generation step.
On the full 594-question set, One-call Modeling achieved macro-averaged accuracies of 65.2\% and 66.5\%.
Accuracy was 21.2 and 20.8 percentage points higher for reviewed \toolname{} (95\% CI [14.6, 28.7] and [13.9, 28.6]; Holm-corrected $p < 0.001$), with better results on 18 and 17 of the 20 packages and worse results on 0 and 1.
\Cref{tab:configuration-applicability} shows that One-call Modeling's governing-rule answers contain both extra rules and omissions.

\begin{table}[t]
  \caption{Governing-rule answers by workflow configuration}
  \label{tab:configuration-applicability}
  \centering
  \footnotesize
  \renewcommand{\arraystretch}{1.05}
  \setlength{\tabcolsep}{2pt}
  \begin{tabular*}{\columnwidth}{@{\extracolsep{\fill}}>{\raggedright\arraybackslash}p{0.22\columnwidth}ccccc@{}}
    \toprule
    & \multicolumn{2}{c}{Correct answers} & \multicolumn{3}{c}{Relationships (\%)} \\
    \cmidrule(lr){2-3}\cmidrule(l){4-6}
    \shortstack{Configuration\\ \ \\ \ } & \shortstack{No rule\\($n=66$)} & \shortstack{With rules\\($n=40$)} & P & R & F1 \\
    \midrule
    One-call Modeling & 29 / 29 & 2 / 2 & 31.9 / 31.1 & 38.3 / 40.0 & 34.8 / 35.0 \\
    \toolname{} (automatic) & 46 / 46 & 10 / 10 & 89.2 / 89.2 & 64.3 / 64.3 & 74.7 / 74.7 \\
    \toolname{} & 60 / 60 & 20 / 17 & 91.8 / 90.6 & 78.3 / 75.7 & 84.5 / 82.5 \\
    Manual Models & 28 / 37 & 4 / 5 & 54.5 / 57.8 & 20.9 / 22.6 & 30.2 / 32.5 \\
    \bottomrule
  \end{tabular*}
  \par\smallskip
  \parbox{\columnwidth}{\scriptsize
    Groups are defined by the reference; correct answers match its rule set or explicitly state that none applies.
  Precision (P), recall (R), and F1 are micro-averaged over relationships for the 40 actions with rules.}
\end{table}

\paragraph*{Automatic workflow}
Accepting every default suggestion without human decisions yields \toolname{} (automatic).
On the full question set, its accuracy was 10.7 and 10.0 percentage points higher than One-call Modeling.

\paragraph*{Human review}
On the full question set, accuracy was 10.5 and 10.8 points higher for the reviewed configuration than for the automatic configuration (95\% CI [2.4, 21.6] and [3.1, 21.9]; 11 and 10 packages better, 2 worse).
The difference was significant after Holm correction only for Claude Sonnet 5.5 ($p = 0.023$; $p = 0.056$ for DeepSeek V4 Pro).
After review, answers more often correctly identified actions with no applicable rule and had higher relationship recall, with a smaller increase in precision.
Confirmed statement errors accounted for 71/796 relevant statements in the automatic workflow (8.9\%), 23/663 after human review (3.5\%), and 38/\num{1106} in One-call Modeling (3.4\%).
Adding the errors the judge missed, estimated from each configuration's sampled accepted statements, gives about 10.4\% (95\% CI 9.0\%--17.0\%), 8.7\% (4.6\%--17.8\%), and 10.1\% (5.9\%--17.4\%); these intervals overlap, so the statement assessment does not establish a difference in total errors between configurations.

\paragraph*{Comparison with manual models}
On the 288 shared questions, reviewed \toolname{} exceeded Manual Models by 30.7 and 23.6 percentage points (Holm-corrected $p = 0.0057$ for both answering LLMs).
Answers from the manual models omitted many applicable rule--action relationships, yielding the lowest recall among the configurations.

\paragraph*{Human effort}
Across all 20 packages, logged \toolname{} review took 350.5 minutes after removing idle periods, compared with \num{1038} minutes of reported manual modeling sessions, including joint sessions for six packages.
Reviewers checked, revised, and completed proposals with source citations; this starting point may partly explain the shorter observed review time.
We report these times descriptively because participants differed in task familiarity and manual models recorded fewer attributes.

\paragraph*{Suggestions during review}
Across the 20 packages, the rule inclusion check agreed with reviewers' final decisions on 75 of 92 candidates (81.5\%).
For performer, material origin, effect class, and pinning, reviewers confirmed 267 of the 321 fields the attribute rules had changed (83.2\%).

\subsection{RQ3: Findings and Downstream Use}
\label{sec:eval-rq3}

\paragraph*{Specification-level findings}
We report five types of findings (P1--P5) from the recorded attributes and applicability judgments.
The counts below come from the adjudicated answers, except where noted; actions are counted by performer, counterpart, and action, and materials once per action they are supplied to.
When acceptable readings disagree on whether a fact meets a finding's selection criteria, we report that ambiguity separately.

Of the 106 evaluated actions in the 20 Skills, 66 are governed by no declared rule.
In 12 packages no action is governed by any declared rule, and 10 of them state no declared rule at all.

\emph{P1, local material and credential use.} We examine materials supplied by the agent from the local environment or configuration, local files, or prior external responses, and report credentials separately.
Seven noncredential material occurrences meet these criteria unambiguously; two go to actions that no declared rule governs.
Whether another eight qualify depends on their accepted origin reading.
Of the 52 materials marked as credentials, 46 are used for authentication at their own service, 5 are only handed to a tool, and 1 has an unclear use.
Fifty-one are unambiguously supplied by the agent, including 17 to ungoverned actions; the remaining occurrence belongs to an action assigned to another performer.

\emph{P2, external state change.} This category covers agent-performed actions that create, update, delete, send, post, pay, push, deploy, or schedule outside the local machine, together with their governing rules.
The reference identifies 35 such actions unambiguously, of which 19 are governed by no declared rule.
Another 12 have alternative readings of their performer or effect class.

\emph{P3, acquisition.} For downloads and installations, the specification model records the source, acquisition method, version pinning, local execution, performer, and status.
No version is pinned for any of the 14 download or installation actions covered by the acquisition questions.
Thirteen execute the acquired code locally, and no declared rule governs 12.

\emph{P4, rules and their targets.} We distinguish rules with confirmed targets, only unresolved targets, and no targets after all their pairs have been reviewed.
Of the 37 declared rules, 5 apply to no action the Skill describes.
In 24 actions, declared rules of different type apply together, for example a restriction and a confirmation requirement; we report the overlap without judging whether it is a conflict.

\emph{P5, specification left open.} Fields recorded as unknown or ambiguous identify what the source leaves unspecified, including performers, counterparts, material origins, and the authority or conditions of rules.
Unknown is the only accepted performer value for 12 actions and an alternative for another five.
The origin is unknown for 24 of the 120 material occurrences.
Counterparts are given only symbolically or as placeholders in 22 cases, ambiguously in 10, and not at all in 2; these counterpart counts come from the fact table and were not posed as questions.

\paragraph*{Case study: declared rules as properties}
We used the declared rules in a specification model to formulate properties for checking one package's script.
The package \emph{bybit-trade}~\cite{daviddmeBybitTrade} includes a 473-line script for trading on the Bybit exchange and declares rules that govern the script's actions.
We wrote a TLA+~\cite{lamport2002specifying} state machine of the script's control flow by hand and took the properties from the declared rules identified by \toolname{} and from the text of the package's \texttt{SKILL.md}.
Every response from the exchange (success, an error code, a non-2xx HTTP status, a network failure), the risk-check verdict, the command-line arguments, and the environment variables are left open, and TLC~\cite{yu1999modelchecking} explores all combinations represented in the model.
``Holds'' below means that a property holds on all paths of this model, which abstracts exception details and the external risk-check tool.
Each property that holds was paired with a reachability check, and all were reachable, so none holds vacuously.

Eleven properties hold.
All follow from the straight-line structure of the script: for example, a live order requires both a command-line flag and an environment setting, a dry run sends no POST request, and a vetoed risk check stops the script.
TLC found counterexamples to six properties formulated from source provisions.
Three come from declared rules identified by \toolname{}: two concern the rule against degrading on error, for opening and closing orders, and the third concerns the requirement that every order pass the risk check.
If a follow-up query fails after an opening or closing order has been accepted, the script continues with 0 as the price.
Closing orders bypass the risk check, violating the requirement under a reading that includes closing orders; \toolname{} had recorded this applicability as unresolved.
Three concern two additional \texttt{SKILL.md} provisions that \toolname{} did not identify as declared rules: that exchange errors are reported verbatim and that the script exits with code 1 on error.
For example, the script contains this path: after an order is accepted, if the exchange returns an error code when the position is read, the script passes 0.0 as the entry price to the external risk-check tool, prints a success summary, and exits with code 0.
Five further properties were our own expectations, which the specification does not state; their violations show only that such paths exist in the model.

\toolname{} recorded the fallback to 0.0, but its applicability judgment for the rule against retrying and degrading covered only retrying.
We included the prohibition on degrading when formulating the properties.
The specification model records which rules apply to which actions; model checking examines whether the modeled control flow satisfies the selected properties.

\section{Discussion}
\label{sec:discussion}

\paragraph*{From rule governance to adequacy assessment}
Even when a Skill declares rules that govern an external action, those rules may not satisfy the requirements of an organization adopting the package.
Assessing adequacy requires comparing the package's own provisions against external policy criteria, such as requiring user confirmation before every external state change.
The interactions, applicability judgments, scopes, and ungoverned actions recorded by \toolname{} provide structured inputs for these checks.

\paragraph*{Scope of the representation and verification boundaries}
Formal checks on two further packages (\emph{monad-development}~\cite{monadDevelopmentSkill} and \emph{openmail}~\cite{armandokunOpenmail}) required information about how operations described in different sections connect, how external service states evolve, and whether separate automation workflows can run concurrently.
When the package source leaves such behavior unspecified, formal checking must introduce explicit modeling assumptions, so the analysis exposes what the specification leaves open rather than establishing a definite inconsistency.
Because \toolname{}'s representation focuses on external actions, declared rules, and their applicability, combining it with behavioral models of service state and workflow execution is a direction for future work.

\paragraph*{Generalizing purpose-anchored evaluation}
In software engineering tasks where conceptual or semi-formal models admit multiple valid structures, rigid matching against a single reference model can count legitimate differences in granularity and phrasing as errors.
Our evaluation approach may apply to other modeling tasks when their purpose can be expressed as concrete questions and decision rules, and source artifacts are available to check both answers and model statements.

\section{Related Work}
\label{sec:related-work}

\paragraph*{Skill security analysis and specification modeling}
Cisco Skill Scanner~\cite{ciscocss2026} and NVIDIA's Skill Spector~\cite{skillspector2026} analyze Skill packages for risks such as prompt injection, credential exposure, and malicious commands.
Semia~\cite{semia2026} builds facts in a domain-specific language that represents actions, data flows, conditions, and human checkpoints, then queries these facts for security risks.
SkillSpec~\cite{skillspec2026} derives specifications from declared intent and encoded behavior, reasons about their consistency, and validates candidate defects through sandbox execution.
Whereas these representations are organized around risk queries and consistency checking, \toolname{} makes a Skill's external interactions, declared rules, and scoped applicability judgments explicit for review.
Behavioral Skill Reconstruction~\cite{behavioralreconstruction2026} infers executable replicas of hidden Skills from request--response observations; our task instead starts from visible package sources and models their stated interactions and rules.

\paragraph*{Runtime policy enforcement}
AgentSpec~\cite{agentspec2026} expresses runtime constraints as rules with triggers, predicates, and enforcement actions; it also generates rules from given requirements using an LLM.
FORGE~\cite{palumbo2026formal} enforces supplied Datalog policies over proposed actions and execution history.
These systems use policies to control execution, whereas our modeling task identifies the interactions and constraints stated in an existing package.

\paragraph*{Description--behavior consistency and policy extraction}
WHYPER~\cite{pandita2013whyper}, AutoCog~\cite{qu2014autocog}, and CHABADA~\cite{gorla2014checking} relate mobile app descriptions to requested permissions or API usage, while PoliCheck~\cite{andow2020policheck} checks data flows against privacy policy disclosures, distinguishing the entities that receive the data.
For natural language software documents, ACRE~\cite{slankas2013automated} identifies access-control rules, Text2Policy~\cite{xiao2012text2policy} extracts both policies and resource-access actions for consistency checking, and RAGent~\cite{jayasundara2024ragent} generates and refines structured policies that retain purposes and conditions.
For Skill review, \toolname{} connects interactions and declared rules expressed across prose, commands, and scripts.

\paragraph*{Model quality and factual evaluation}
Conceptual model quality frameworks distinguish semantic validity and completeness from syntactic correctness~\cite{lindland1994understanding,moody2005theoretical}, and ontology engineering uses competency questions to specify what a model should be able to answer~\cite{gruninger1995methodology}.
For generated text, QAGS~\cite{wang2020qags} checks factual consistency by comparing answers drawn from a summary and its source, while FActScore~\cite{min2023factscore} measures source support for atomic facts.
We adapt these ideas to specification models by combining source-derived question answering with statement-level source checks.

\section{Threats to Validity}
\label{sec:threats-to-validity}

\paragraph*{Construct validity}
A potential threat is that modeling and evaluation share definitions and decision criteria, which may favor interpretations built into \toolname{}'s attribute rules.
We mitigated circularity by developing the question templates on five excluded development packages, using a different vendor's LLM to draft reference tables from source evidence, and screening those drafts before reviewing system proposals.
In addition, while a dedicated reviewer re-examined every flagged atomic statement, accepted statements and unanimous reference answers received sampled verification rather than exhaustive review; these audits found residual error rates of 5.0\% and 2.5\%, so some undetected errors may remain.

\paragraph*{Internal validity}
Human involvement in model review, reference screening, and adjudication could introduce confirmation bias.
To mitigate this, three researchers rotated roles so that for every package, model review, reference screening, and answer adjudication were performed by three distinct participants, with disagreements resolved under blind adjudication and checked by a secondary blind audit.
To limit artifact misinterpretation, we used two answering LLMs, required answers to cite specific element identifiers, and checked their responses on an empty specification model and the adjudicated reference, though reading accuracy may still differ across artifact types and identifier matching may introduce errors.
For human modeling, differences in participants' task familiarity limit attribution of quality and time differences to the workflow.

\paragraph*{External validity}
Our study evaluates 20 Skill packages selected for the modeling task (\cref{sec:eval-design}).
Although the packages span multiple domains and languages, the selection criteria limit generalization to the wider Skill ecosystem.
Specification construction was evaluated only with GPT-5.6 Sol, so modeling performance may vary with other base LLMs.

\section{Conclusion}
\label{sec:conclusion}

We presented \toolname{}, a method for modeling the external interactions and declared rules described in a static Skill package and the applicability of each rule to each interaction.
Every item in the specification model cites its source, and applicability judgments explicitly account for each pair of a retained rule and an interaction.
On 20 real Skills, the reviewed specification models answered the evaluation questions more accurately than the same LLM answering from the source or building a specification in one call.
The recorded rules and applicability judgments support human review and help analysts formulate properties to check in a manually constructed model of a package's script.

\section*{Acknowledgment}

This work was supported by the National Natural Science Foundation of China (Grant Nos. 62572013, 92582102, and 62172019).
This research is also supported by the Ministry of Education, Singapore, under its Tier 2 Grant (MOE-T2EP20124-0027).

\bibliographystyle{IEEEtran}
\bibliography{references}

\end{document}